\documentclass[a4paper,fleqn]{cas-dc}
\usepackage{lineno}
\usepackage[authoryear]{natbib}
\bibpunct{(}{)}{;}{a}{,}{,}
\usepackage{hyperref}
\usepackage{multirow}
\usepackage{amsmath}
\usepackage{rotating,float,caption}
\usepackage{setspace}   

\def\tsc#1{\csdef{#1}{\textsc{\lowercase{#1}}\xspace}}
\tsc{WGM}
\tsc{QE}
\tsc{EP}
\tsc{PMS}
\tsc{BEC}
\tsc{DE}

\begin{document}
\let\WriteBookmarks\relax
\def\floatpagepagefraction{1}
\def\textpagefraction{.001}
\shorttitle{\texorpdfstring{Mars Trojan 1999 UJ\textsubscript{7}, T-type asteroids and the martian moons}}
\shortauthors{A.~A.~Christou et~al.}

\title [mode = title]{\texorpdfstring{Visible region spectral similarity of low-albedo Mars Trojan 1999 UJ\textsubscript{7} to T-type asteroids and to the martian moons}{}}



\author[1]{Apostolos A.~Christou}[orcid=0000-0002-3941-6586]
\cormark[1]
\ead{Apostolos.Christou@armagh.ac.uk}
%
\credit{Writing - review \& editing, Writing - original draft, Supervision, Visualization, Validation, Software, Methodology, Investigation, Formal analysis, Conceptualization, Funding acquisition, Data Curation}
\address[1]{Armagh Observatory and Planetarium, College Hill, Armagh BT61 9DG, Northern Ireland, United Kingdom}

\author[2]{Galin Borisov}[orcid=0000-0002-4516-459X]
\credit{Writing – review \& editing, Resources, Visualization, Software, Investigation}
\address[2]{Institute of Astronomy with NAO, Bulgarian Academy of Sciences, 72 Tsarigradsko Chauss\'ee Blvd, BG-1784, Sofia, Bulgaria}

\author[3]{Stanley F.~Dermott}[orcid=0000-0002-0027-6248]
\credit{Resources, Conceptualization}
\address[3]{Department of Astronomy, University of Florida at Gainesville, Gainesville, FL 326112055, USA}







\cortext[cor1]{Corresponding author}

\doublespacing

\begin{abstract}
Visible-band spectrophotometry of (121514) 1999 $\mbox{UJ}_{7}$, a low-albedo dynamically stable resident at the $\mbox{L}_{4}$ Lagrangian point of Mars, was carried out with the OSIRIS imager/spectrograph on the 10.4m Gran Telescopio Canarias. We classify the linear, generally featureless spectrum as T-type or D-type in the Bus taxonomy or M-/P-class in the recent \citet{Mahlke.et.al2022} taxonomy. We also report the detection of a shallow ($\sim$1\%) absorption feature centred at 0.63-0.64\,$\mu$m, possibly related to water-of-hydration 0.7-$\mu$m absorption found in spectra of other low-albedo asteroids. The moderately high slope ($\sim$0.6\,$\mu\mbox{m}^{-1}$) and position of the shallow absorption match features found in visible spectra of T-type main-belt asteroids as well as spectra of the martian moons. Analysis of the new spectrum strengthens the case that this Mars Trojan is a volatile-rich early migrant from the outer solar system.
\end{abstract}
\doublespacing


\begin{highlights}
\item A high-quality 0.5-0.9\,$\mu$m spectrum of $\mbox{L}_{4}$ Mars Trojan (121514) 1999 UJ\textsubscript{7} was obtained 
\item The spectrum shows evidence for phyllosilicate minerals on the asteroid surface
\item (121514) is a spectral match to Phobos, Deimos and T-type Main Belt asteroids
\item A shared surface composition and/or evolution/modification processes are suggested
\end{highlights}

\maketitle
\doublespacing

\section{Introduction \label{sec:introduction}}
At 1.5 astronomical units from the Sun, the martian Trojan asteroids likely date from the earliest period of the solar system's history \citep{Scholl.et.al2005,Christou2013,Polishook.et.al2017}. Spectroscopic observations show the Trojans at the $\mbox{L}_{5}$ Lagrangian equilibrium point of Mars to be rocky, geologically processed material \citep{Rivkin.et.al2003,Rivkin.et.al2007,Borisov.et.al2017,Polishook.et.al2017,Christou.et.al2021}. On the other hand, the featureless spectra of the two known $\mbox{L}_{4}$ Trojans (121514) 1999 $\mbox{UJ}_{7}$ and 2023 $\mbox{FW}_{14}$ combined with the low geometric albedo of (121514) \cite[$p_{V}$=0.047$\pm$0.023;][]{Nugent.et.al2015}, suggests a primitive surface composition and an original formation location beyond the solar system snow line \citep{Rivkin.et.al2003,Borisov.et.al2018,delafuentemarcos2024}.

With an estimated diameter $D$=2.5$\pm$0.5 km \citep{Nugent.et.al2015}, (121514) is the largest known Mars Trojan. A red slope and lack of strong absorptions in a visible spectrum of this asteroid \cite[][R03 hereafter]{Rivkin.et.al2003} led to a Tholen/Bus classification of X or T \citep{Tholen1984,Bus1999}. A second visible spectrum reported in \citet{Borisov.et.al2018} (B18 hereafter) shows instead a negative slope and evidence for a feature at 0.55-0.7\,$\mu$m similar to that found in some C-type asteroids, suggesting past interaction with liquid water \citep{Lebofsky1980,VilasGaffey1989,Vilas.et.al1994, Fornasier.et.al2014,Morate.et.al2016}. 

The martian satellites Phobos and Deimos have been intensely studied both from the ground and by spacecraft near Mars \citep{MurchieErard1996,Murchie1999,Rivkin.et.al2002a,Pajola.et.al2012,Glotch.et.al2018,Mason.et.al2023}. This sustained level of scientific scrutiny has, however, not yet brought a consensus as to the moons' bulk composition, a key discriminator between origin narratives \citep{Rosenblatt2011,Fraeman.et.al2014,Wargnier.et.al2025}. The expected return of Phobos samples to Earth by the upcoming martian Moons eXploration (MMX) mission \citep{Kuramoto.et.al2022} will bring the next step in elucidating the moons' nature and the question of their origin \citep{Kuramoto2024}. 

The observed spectral similarity between these moons and the $\mbox{L}_{4}$ Trojans is potentially indicative of a shared composition and/or common surface evolution/modification processes  \citep{MurchieErard1996,Rivkin.et.al2002a,Fraeman.et.al2014,Wargnier.et.al2025}, but the generally low S/N of available spectrophotometric information on the Trojans does not allow firm conclusions to be drawn as yet.

Here we report on a new 0.5-0.9\,$\mu$m spectrum of (121514) obtained at the 10.4m Gran Telescopio Canarias (GTC) with the Optical System for Imaging and Low Resolution Integrated Spectroscopy (OSIRIS) camera/spectrograph \citep{Cepa.et.al2000,Cepa2010}. The new data cover a similar wavelength range as previously obtained spectra but with a significantly higher S/N ($\gtrsim$100 @0.55\,$\mu$m), permitting a re-examination of the nature of this Mars Trojan.  

The paper is organised as follows: In the next Section we detail our spectrophotometric observations and the data reduction. In Section~\ref{sec:results} the reduced spectrum is taxonomically classified and compared to previously obtained spectra of the asteroid, spectra of Main Belt asteroids and of the moons of Mars. Here we also report the detection of a weak absorption feature not apparent in previous data. Section~\ref{sec:discussion} discusses the implications of our findings for the likely composition and origin of (121514). Finally, Section~\ref{sec:conclusions} presents our main conclusions and sets out avenues for future work.
\begin{table}
\centering
\caption{Circumstances of the GTC OSIRIS observations.}\label{TBL:Obs}
\begin{tabular}{@{}l@{ }ccccc@{ }c@{}}
\toprule
Target & $r_{h}$ & $\Delta$ & V & Phase & Airmass & Solar \\
Name & (au) & (au) & Mag & (${}^\circ$) & z &  Analogue \\
\hline \noalign{\smallskip}
(121514) & 1.537 & 0.576 & 17.7 & 13.7 &1.04 & 20 LMi\\
\bottomrule
\end{tabular}
\end{table}

\section{Observations and data reduction \label{sec:observations}}
We observed (121514) with GTC OSIRIS in service mode (GTC program {\tt GTCMULTIPLE2A-18BFLO}) on the night of 11/12 February 2019 (Table~\ref{TBL:Obs}). Two 450s exposures were obtained with the R300R grism (wavelength range 0.48-1.00\,$\mu$m) and a second-order cutter filter, which cuts out the light blueward of 495 nm with 2$\times$2 binning, resulting in a 1.23"-wide slit and an effective dispersion $R$=$348$. The solar analogue star 20 Leonis Minoris \cite[V=5.37;][]{Hardorp1978} was observed under the same instrument configuration and airmass as the asteroid with the stellar image defocused to avoid saturating the detector.

Spectral images were bias and flat-field corrected with lamp flats from the GTC Instrument Calibration Module using {\tt IRAF}. Following sky background subtraction, the one-dimensional spectra were extracted and wavelength-calibrated using Xe+Ne+HgAr lamps. After the two spectra were added together to increase the S/N, the asteroid and solar analogue spectra were aligned and the asteroid spectrum divided by that of the solar analogue. Finally, the data values were normalized to unity at 0.55\,$\mu$m. The reduced asteroid spectrum used in the analysis to follow spanned the wavelength range 0.50-0.93\,$\mu$m. 
\begin{figure}
\centering
\hspace{3mm}\includegraphics[width=0.63\columnwidth,angle=90]{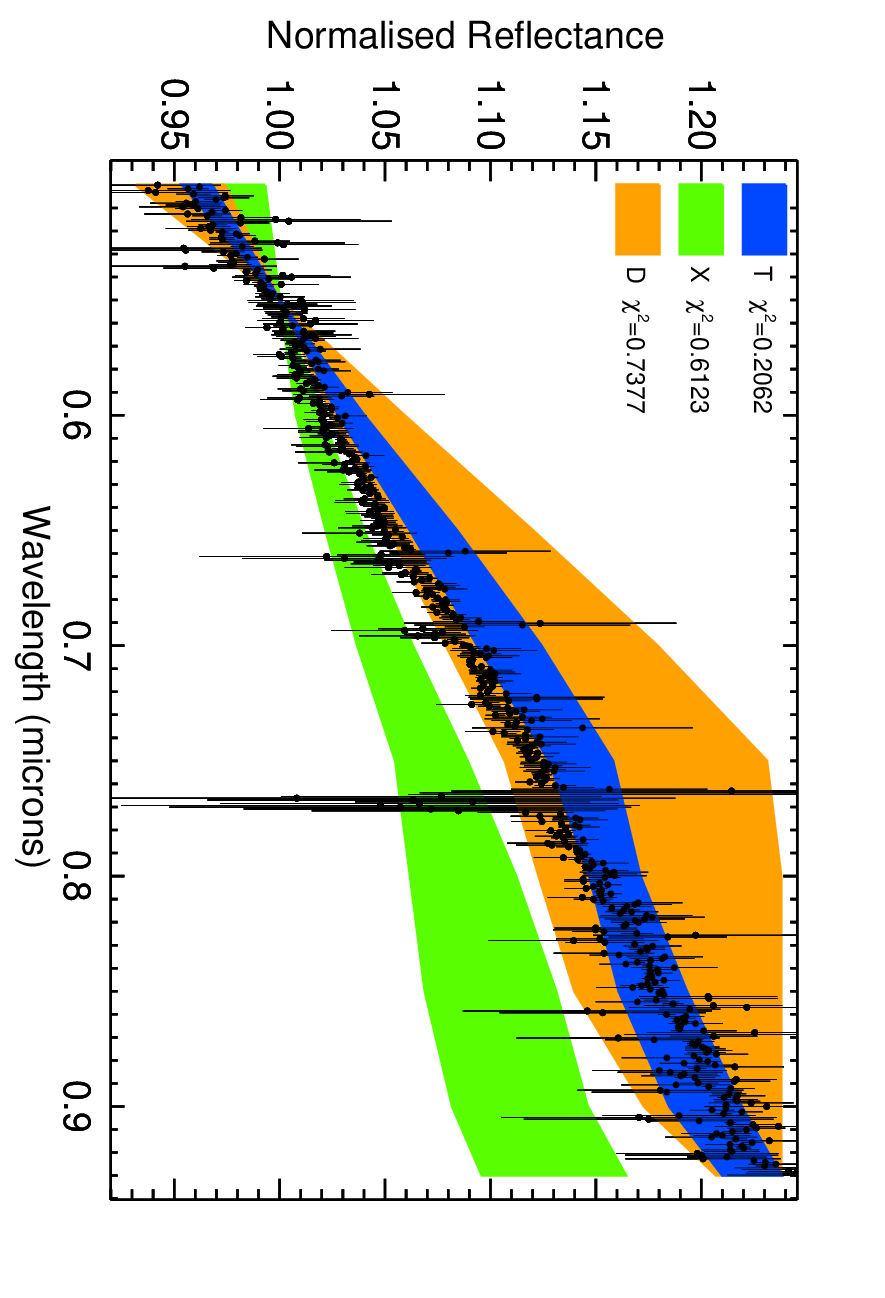}\vspace{-2mm}
\includegraphics[width=0.93\columnwidth,angle=0]{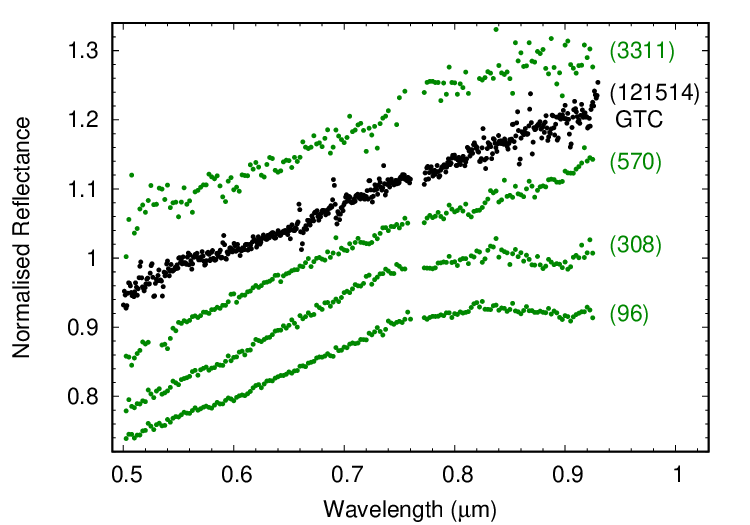}\vspace{-3mm}
\flushleft\hspace{1.5mm}\includegraphics[width=0.9\columnwidth,angle=0]{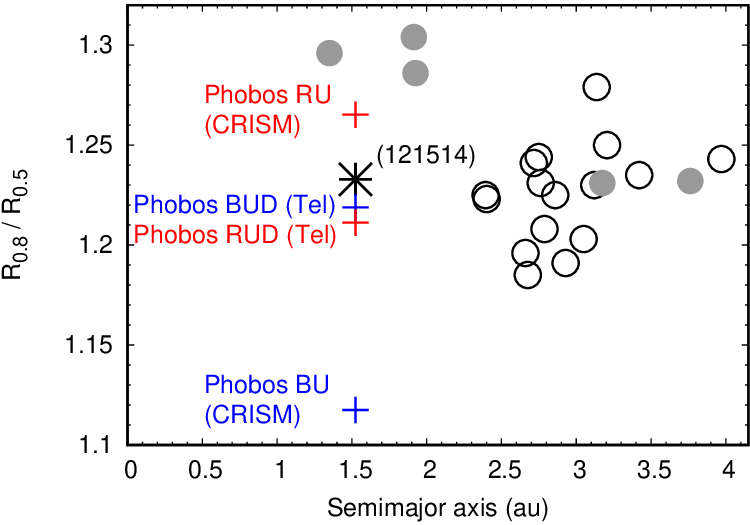}
\caption{Top: Highest-ranking Bus taxonomic matches to (121514). Coloured regions span one standard deviation in reflectance about the mean. 
Middle: Comparison of our (121514) spectrum to SMASSII spectra of Bus-DeMeo T-type MBAs. Spectra are vertically offset for clarity. Bottom: T-type asteroid 0.8/0.5\,$\mu$m band ratios from \citet{Kwon.et.al2022}. Open black points: MBAs; Filled grey points: NEAs. The asterisk (*) represents the value for (121514). Color-coded plus (+) signs correspond to MRO CRISM (labelled ``Phobos'') and telescopic \citep{Binzel.et.al2001,Binzel.et.al2004} (unlabelled) spectra of the red and blue Phobos spectral units in \citet{Fraeman.et.al2014}.
}
\label{FIG:121514_Spectra}
\end{figure}

\section{Results \label{sec:results}}
\subsection{Taxonomic classification \label{sec:taxonomy}}
The GTC visible spectrum is red-sloped and lacking strong absorptions (Fig.~\ref{FIG:121514_Spectra}, top panel). We classified the spectrum within the Bus-DeMeo taxonomy \citep{DeMeo.et.al2009}
by calculating the quantity \citep{Popescu.et.al2012,Borisov.et.al2018}
\begin{equation}
\label{eq:chi2}
{\rm \chi}^{2}_{tax} = \sum_{i}^{N} \frac{\left(o_{i} - m_{i,tax}\right)^{2}}{m_{i,tax}}
\end{equation}
between the observed $N$-point spectrum and a model taxonomic type spectrum sampled at the same wavelengths as the observations. The quantities $o_{i}$ and $m_{i,tax}$ represent the observed and model reflectances at the $i$th wavelength. As there is no spectral information longward of 0.93$\,\mu$m, the taxonomy is essentially that of \citet{Bus1999} and the SMASSII survey \citep{BusBinzel2002a,BusBinzel2002b} that relies solely on visible region data. Reflectance values for the Bus-Demeo taxonomic definitions \citep{DeMeo.et.alDB2009} were resampled by interpolation and compared with the spectral data at the same wavelengths. The highest-ranking taxonomies from this procedure are shown in Fig.~\ref{FIG:121514_Spectra}, top panel. While somewhat steeper than X-type spectra, the (121514) spectrum is compatible with both T- and D- types, with the former being the better fit (${\rm \chi^{2}_{\rm T}}$$\sim$0.21 vs ${\rm \chi^{2}_{\rm D}}$$\sim$0.74) owing to the narrower range of reflectance values spanned by T-type asteroids.

Confidence in the Bus T-type classification of (121514) is further provided by comparing the GTC spectrum to SMASSII spectra of other T-type\footnote{Selected using taxonomical information at the NASA Planetary Data System; https://pds.nasa.gov/ds-view/pds/viewProfile.jsp?dsid=EAR-A-5-DDR-TAXONOMY-V4.0} Main Belt asteroids (MBAs): (96) Aegle, (308) Polyxo, (570) Kythera and (3311) Podobed (Fig.~\ref{FIG:121514_Spectra}, middle panel). We compare each spectrum with (121514) by replacing the model reflectances $m_{i,tax}$ in Eq.~\ref{eq:chi2} with the corresponding asteroid reflectances. For this set of spectra we obtain $\chi^{2}$$\lesssim$$0.2$ with Podobed the best match overall, though we note that Podobed's spectrum is noisier than the other data. In the Polyxo and Aegle spectra there is evidence of structure at $\sim$0.55\,$\mu$m and of a slope change longward of 0.75\,$\mu$m. The latter feature is often present in T-type spectra \citep{BusBinzel2002b,DeMeo.et.al2009} but is not evident in the (121514) spectrum. Nevertheless, the flat 0.9-1.0\,$\mu$m profile of the R03 spectrum (see next Section) may indicate a slope change at the longer wavelengths.

 \citet{Kwon.et.al2022} compared the ratios $R_{0.8}$/$R_{0.5}$ of reflectances at 0.5 and 0.8\,$\mu$m in T-type asteroid spectra, finding an average value of 1.21-1.22 for a set comprised of eight T-type MBAs and two T-type near-Earth asteroids (NEAs) with semimajor axis a $>$ 2 au, but $\sim$1.3 for three NEAs with a $<$ 2 au (Figure~\ref{FIG:121514_Spectra}, bottom panel).
For the GTC spectrum this ratio is 1.23, implying that (121514) is more similar to the group with semimajor axes in the Main Belt.

The new probabilistic albedo-informed taxonomic system of \citet{Mahlke.et.al2022} comprises three main complexes, C, M\footnote{This effectively replaces the Bus-DeMeo X-complex} and S, with the Bus-DeMeo T-type subsumed into the higher albedo M-class under the eponymous complex. Since we utilise both the Bus and the \citeauthor{Mahlke.et.al2022} taxonomies in this work, we adopt the term ``type'' to refer to Bus spectral classes while reserving ``class'' for the \citeauthor{Mahlke.et.al2022} taxonomy.
%
 We used the {\tt classy} s/w tool\footnote{https://github.com/maxmahlke/classy} to classify the GTC spectrum in the new taxonomic system with the same value $p_{V}$=0.047$\pm$0.023 for the geometric albedo as \citet{Wargnier.et.al2025}, originally from \citet{Nugent.et.al2015}. We obtain most likely classifications of M- (68\%) or P- (11\%) for this spectrum, while the Gaia (see next Section) and R03 spectra are M-class (51-54\%) or C-class (11-12\%) respectively. For the blue-sloped B18 spectrum we obtain a C- classification (95\%). As a robustness test, we repeated the procedure for the GTC spectrum five times, each time removing different portions - up to 50\% - of the data near telluric line locations, finding that {\tt classy} returned the same classification as when the full spectrum was used.
These outcomes are consistent with the conclusion of \citet{Wargnier.et.al2025}, based in part on their classification of the R03 and B18 spectra, that $\mbox{L}_{4}$ Trojans (121514) and 2023 $\mbox{FW}_{14}$ belong to the C-complex.

\subsection{Spectral slope variability \label{sec:slope}}
Figure~\ref{FIG:Spectral_Features}, top left panel compares literature spectra of (121514) where we removed data at 0.760-0.772\,$\mu$m affected by telluric contamination. A 16-point spectrum of the asteroid was also identified within the Gaia DR3 catalogue \cite[][ red points]{Gaia_DR3}. In the analysis that follows, we omit data points at 0.374, 0.418, 0.990 and 1.034\,$\mu$m with the highest uncertainty from the Gaia spectrum and further correct the reflectance at 0.462 and 0.506\,$\mu$m for instrumental reddening by scaling the respective values by
1.02$\times$ and 1.01$\times$ \citep{Tinaut-Ruano.et.al2023}.
\begin{table}
\centering
\caption{Obtained spectral slope and observational phase angle of obtained (121514) spectra to-date. Values in brackets are the respective 1-$\sigma$ uncertainties from the fit.}
\begin{tabular}{lrc}
\toprule
Data & Spectral Slope & Phase \\
Source & S' ($\mu\mbox{m}^{-1}$) & angle (${}^{\circ}$) \\
\hline \noalign{\smallskip}
GTC & +0.624 (0.008)  &  14  \\
Gaia DR3  & +0.245 (0.041) &  --  \\
R03 & +0.582 (0.191)  & 33 \\
B18 & $-$0.511 (0.244)  & 37 \\
\bottomrule
\end{tabular}
\label{TAB:Spectral_Slopes}
\end{table}

We compare the GTC, R03, B18 and Gaia spectra by calculating the slope S' = dS/d$\lambda$ / $S_{\rm 0.55}$ between 0.55 and 0.90\,$\mu$m \citep{LuuJewitt1990,Fornasier.et.al2014,Morate.et.al2016} where dS/d$\lambda$ is the reflectance rate of change, and $S_{\rm 0.55}$ is the reflectance at 0.55\,$\mu$m. Obtained S' values are listed in Table~\ref{TAB:Spectral_Slopes}. The GTC and R03 spectra share the same slope within the uncertainties, while a similarly positive but somewhat shallower slope is found for the Gaia spectrum. The negative slope of the B18 data is, however, at odds with the other spectra.

Potential causes for spectral slope differences  among measurements of single low-albedo asteroids or analogue material samples include variations in surface properties such as regolith grain size or composition, the action of space weathering \citep{Cloutis.et.al2011b,Binzel.et.al2015,Lantz.et.al2017,Cloutis.et.al2018,Lantz.et.al2018,Lazzarin.et.al2018,Perna.et.al2018}, or observation geometry effects \citep[``phase reddening'';][]{Perna.et.al2018}. Because the R03 and B18 spectra were acquired at similar phase angles (Table~\ref{TAB:Spectral_Slopes}), we consider that phase reddening is unlikely to be the culprit.
\citet{Borisov.et.al2018} attributed the slope difference to rotational variability of surface properties and, since the slope of the GTC and R03 spectra are similar, that hypothesis extends to the GTC data as well. The shallower positive slope of the Gaia spectrum is consistent with some degree of surface variability, since spectral reflectances in the Gaia DR3 catalogue are pointwise averages of observations of the target asteroid at different epochs during the 30 months covered by that data release \citep{Gaia_DR3}. The range of slope variation observed among the R03, Gaia and GTC spectra is well within that of low-albedo Main Belt asteroids \citep{Fornasier.et.al2014,Morate.et.al2016}. On the other hand, we are not aware of any other km-class asteroid with the high degree of slope variation implied by the blue B18 spectrum. The unusually long residence time of the asteroid at its present location may somehow be involved, but additional observations are needed to confirm this.
\begin{table}
\centering
\caption{Characteristics of the 0.7\,$\mu$m band in reflectance spectra in this study. Values in brackets represent the respective 1-$\sigma$ uncertainties applied to the last two digits of the estimates.}
\begin{tabular}{@{}l@{ }rrr}
\toprule
 & d & $\lambda_{C}$ & $w$\\
Spectrum ID & (\%) & ($\mu$m) & ($\mu$m) \\
\hline \noalign{\smallskip} 
(121514) & 0.96 (11) &  0.633 (05) & 0.0349 (45) \\
(570) Kythera& 2.31 (08)  & 0.651 (02) & 0.0440 (19)\\
Tel Phobos RUD & 3.45 (20) & 0.659 (03) & 0.0475 (35)\\
\bottomrule
\end{tabular}
\label{TAB:Spectral_Feature}
\end{table}

\subsection{0.65\,$\mu$m feature detection \label{sec:absorption_feature}}
\begin{figure*}
\centering
\hspace{-2mm}\vspace{-5mm}\includegraphics[width=1.03\columnwidth]{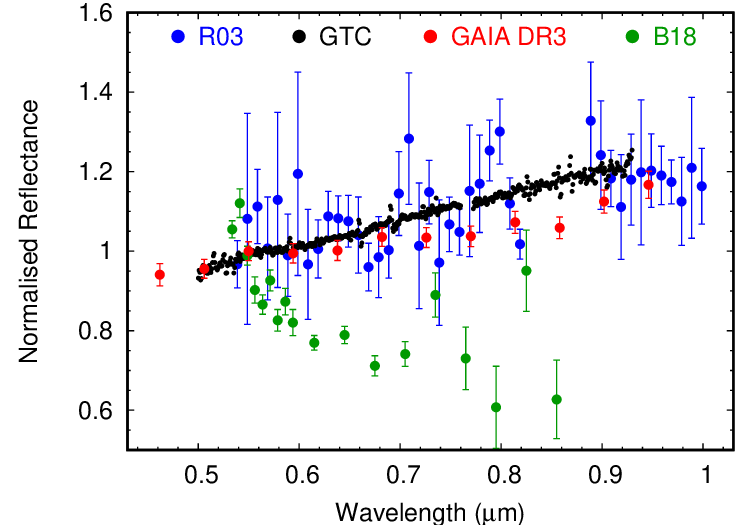}\hspace{2mm}\includegraphics[width=0.98\columnwidth,angle=0]{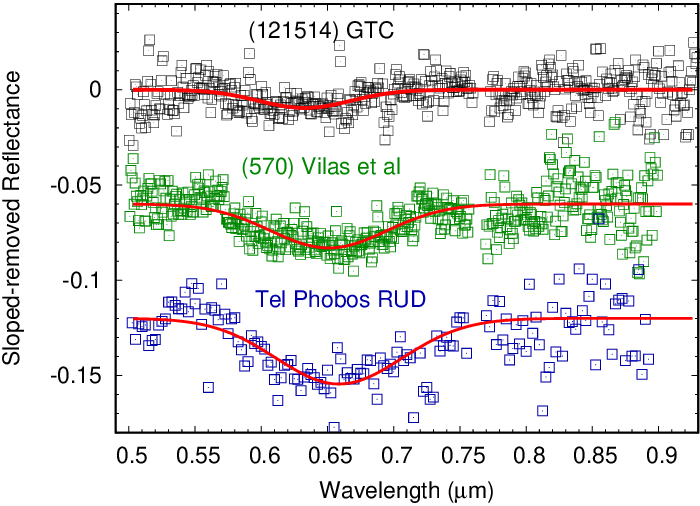}\\
\vspace{8mm}\noindent\includegraphics[width=0.98\columnwidth,angle=0]{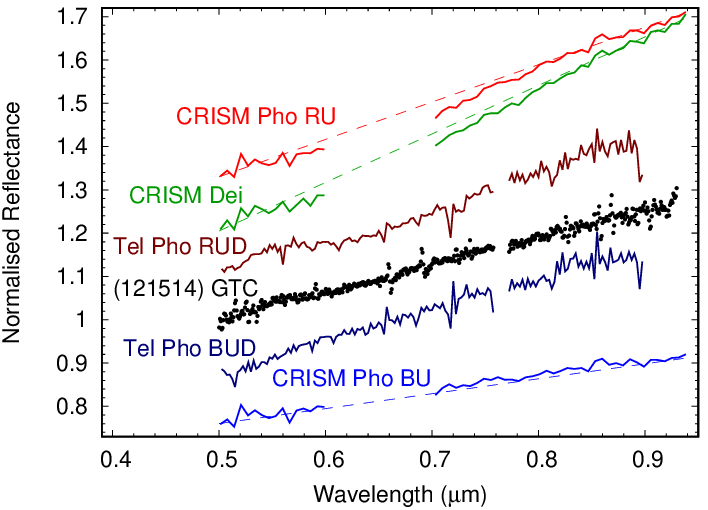}\hspace{3mm}\includegraphics[width=0.96\columnwidth,angle=0]{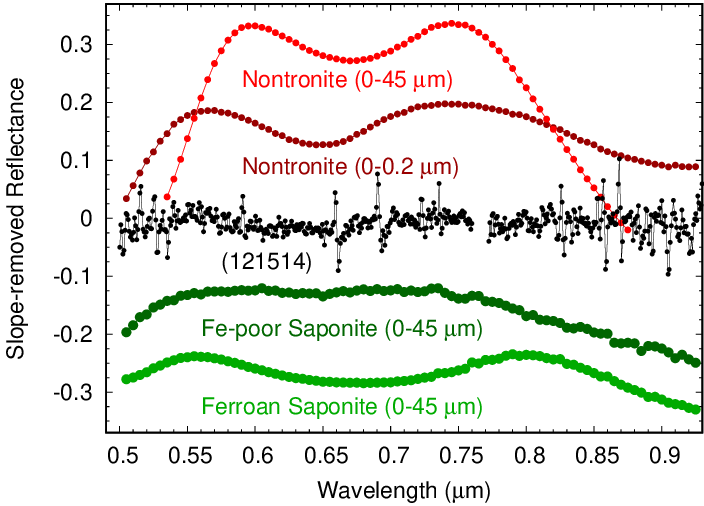}
\caption{Top Left: Comparison of literature spectra of (121514) to the GTC spectrum in this work (black points): \citet{Rivkin.et.al2003} (blue points), \citet{Borisov.et.al2018} (green points) and Gaia DR3 (red points). Top right: Sloped-removed visible spectra with the 0.65\,$\mu$m absorption feature: Mars Trojan (121514), T-type asteroid (570) Kythera from \citet{Vilas.et.al2020} and SMASSII spectrum of Phobos. Red lines represent Gaussian fits to the data. Bottom left: Comparison of the (121514) spectrum to SMASSII and MRO CRISM spectra of Phobos and Deimos. Dashed lines represent a linear continuum between 0.5 and 0.85\,$\mu$m. Adapted from Fig.~4, top panel of \citet{Fraeman.et.al2014}. Bottom right: Spectral comparison of (121514) with nontronite (Dark red: ``Nontronite \#23 from Bingham by Will Gates''; Bright
red: ``NON101'')
and saponite (Dark green: ``SAP102''; Bright green: ``SAP103''). See also Fig~1c of \citet{Cloutis.et.al2011a}. Spectral data in this panel are 2$\times$ vertically exaggerated for clarity.}
\label{FIG:Spectral_Features}
\end{figure*}

Often seen in spectra of low-albedo asteroids \cite[eg][]{Fornasier.et.al2014,Morate.et.al2016}, absorptions near 0.7\,$\mu$m are attributed to the presence of Fe-bearing phyllosilicates and are typically accompanied by absorptions due to hydration/hydroxylation near 3\,$\mu$m \citep{VilasGaffey1989,Vilas1994,Rivkin.et.al2002b}. 
Asteroids with positive detection of the feature are classified as Ch- or Cgh-type \citep{BusBinzel2002a}.
While our observations do not confirm the moderately deep ($\sim$6\%) feature in the B18 spectrum, a shallower ($\sim$1\%) absorption at 0.60-0.65\,$\mu$m is nevertheless present (Fig.~\ref{FIG:Spectral_Features}, top right panel). 

We extracted the depth $d$, width $w$ and centre wavelength $\lambda_{c}$ of the feature by performing a Levenberg-Marquardt nonlinear least-squares fit to the data of a negative Gaussian function
\begin{equation}
g(\lambda)=-d \exp{\left[-0.5\left(\frac{\lambda-\lambda_{c}}{w}\right)^{2}\right]}\mbox{,}
\end{equation}
following continuum removal. \citet{Morate.et.al2016} used a fourth-order spline fit to the data and divided by a straight line fitted to the data at 0.54-0.56\,$\mu$m and 0.86-0.88\,$\mu$m to obtain the feature depth and central position. Because the (121514) feature is at shorter wavelengths than those investigated by \citeauthor{Morate.et.al2016} and the general absence of features at longer wavelengths, we chose instead to fit a linear continuum only to reflectance data longward of 0.75\,$\mu$m. Our model then passes through the $\sim$0.55\,$\mu$m `shoulder' at the shortward edge of the feature (Fig.~\ref{FIG:Spectral_Features}, top right panel)
rather than tangent to it as in \citet{Morate.et.al2016}, meaning that $d$ may be slightly underestimated in our fits. Also, due to moderate telluric contamination at 0.66-0.70\,$\mu$m (Figure~\ref{FIG:Spectral_Features}, bottom left panel), we consider that $\lambda_{c}$ and $w$ solutions as high as $\sim$0.64\,$\mu$m and $\sim$0.04\,$\mu$m respectively are also possible.

We compared our $\lambda_{c}$ and $d$ estimates for (121514) to a set of 0.7\,$\mu$m features detected in GTC OSIRIS spectra of 53 asteroids in the C-type (163) Erigone Main Belt family \citep{Morate.et.al2016} with positive detection of the feature. This set have 1-3\% band depths and band centres in the range 0.66-0.78\,$\mu$m, while the (121514) feature has $d$$\lesssim$1\% and $\lambda_{c}$$\sim$0.63\,$\mu$m suggesting these are different absorptions.

A closer match to the (121514) feature in terms of band centre location - and considering the Bus classification of the spectrum - is a 0.6-0.65\,$\mu$m absorption in spectra of large ($D$$>$80 km) T-type asteroids \citep{Kwon.et.al2022}. In Fig.~\ref{FIG:Spectral_Features}, top right we compare the (121514) feature with a similar absorption in a spectrum of (570) Kythera from \citet{VilasGaffey1989} \cite[cf Fig.~6 of][]{Kwon.et.al2022}. We note this is a different spectrum from the SMASSII Kythera spectrum in Fig.~\ref{FIG:121514_Spectra}, middle panel that shows little or no absorption. Detection of this feature for a $\sim$2 km martian Trojan suggests it is probably also present on fainter, $<$50 km T-type MBAs as hypothesized by \citet{Kwon.et.al2022}.

\subsection{(121514) and the martian moons \label{sec:martianmoons}}
Reflectance spectra of Phobos and Deimos surface units group into either steeper-sloped ``Red Unit'' (RU) profiles or less-red ``Blue Unit'' (BU) profiles, with the latter group associated with freshly-exposed material in the vicinity of Stickney crater on the Mars-facing hemisphere of Phobos \citep{MurchieErard1996,Murchie1999,Fraeman.et.al2014}. 
\citet{Wargnier.et.al2025} applied the \citet{Mahlke.et.al2022} taxonomy to visible/near infrared single-scattering-albedo spectra of Phobos and Deimos obtained by the Compact Reconnaissance Imaging Spectrometer for Mars (CRISM) instrument onboard the Mars Reconnaissance Orbiter (MRO) spacecraft \citep{Fraeman.et.al2014}. The authors found the RU spectrum more compatible with the reddest D- and Z- classes
, while the BU spectrum was more similar to the less-red P- and M- classes. 

Figure~\ref{FIG:Spectral_Features}, bottom left panel compares the GTC spectrum to Phobos and Deimos visible spectra from \citet{Fraeman.et.al2014}.
Observed gaps in the CRISM spectra are caused by a boundary between detector-mounted filters on the instrument. This spectral set also includes disk-integrated telescopic spectra of Red Unit Dominated (RUD) and Blue Unit Dominated (BUD) hemispheres of Phobos obtained as part of a Near Earth Asteroid spectroscopic campaign \citep{Binzel.et.al2001,Binzel.et.al2004}. Slope-wise, the (121514) spectrum appears to match the telescopic spectra better than the CRISM spectra. This is also illustrated by the similar 0.8/0.5 band ratio of (121514) and the Phobos telescopic spectra (red and blue unlabeled symbols in Fig.~\ref{FIG:121514_Spectra}, bottom panel). Since the single-scattering-albedo CRISM spectra are independent of lighting and viewing angles, the observed slope differences are likely caused by the smaller surface footprint of CRISM compared to the disk-integrated telescopic measurements. In other words, the spectral profiles of the telescopic data probably result from the blending together of the CRISM RU and BU profiles. The blend hypothesis is corroborated by the bracketing in of the two Phobos telescopic 0.8/0.5\,$\mu$m band ratios by the CRISM band ratios.  

An 0.65\,$\mu$m absorption in Phobos RU and Deimos spectra has been reported by several investigations \cite[see Table 1 of][]{Mason.et.al2023}. The feature in the RUD Phobos spectrum closely resembles the (570) Kythera feature (Fig.~\ref{FIG:Spectral_Features}, top right and Table~\ref{TAB:Spectral_Feature}), while it is broader and deeper than the (121514) feature and altogether absent in the BU spectrum. If the blend model applies also to (121514) and other T-type asteroids, the smaller absorption depth on the Trojan spectrum may reflect a higher contribution from feature-free BU material than on the Phobos and Kythera spectra. Additional rotationally-resolved spectrophotometry of (121514) with similar S/N to the GTC spectrum would explore the blend hypothesis by mapping the spectral slope and 0.65\,$\mu$m absorption strength across the asteroid surface.

\section{Discussion: Composition and origin of (121514) \label{sec:discussion}}
The Tholen/Bus T-type has previously been associated with thermally-altered carbonaceous chondrite (CC) material \citep{Bell.et.al1989} and the presence of troilite \citep{Britt.et.al1992}. 
\citet{Kwon.et.al2022} identified 2.7-2.8\,$\mu$m phyllosilicate mineral absorptions on T-type asteroid spectra similar to those found on spectra of C-type asteroid (1) Ceres and of Jupiter Trojans, bodies thought to have formed $\gtrsim$10 au from the Sun in the protoplanetary disk \citep{NeveuVernazza2019}. A lack of strong spectral absorptions longward of 3\,$\mu$m indicating availability of $\mbox{NH}_{3}$, $\mbox{CO}_{2}$ and CO, led \citeauthor{Kwon.et.al2022} to conclude that T-types may have formed closer to the Sun ($\sim$5-10 au) than those other bodies \citep{Rivkin.et.al2022}. 

The 3.0-$\mu$m and 0.7-$\mu$m bands are correlated, so that spectra with the OH-band often show also the hydration band but not vice versa \citep{Vilas.et.al1994,Fornasier.et.al2014,Rivkin.et.al2015,Usui.et.al2019}, possibly on account of the higher S/N needed to resolve the weaker 0.7\,$\mu$m absorption \cite[typically $\sim$1-6\%;][]{VilasGaffey1989,Fornasier.et.al2014}. On the other hand, heating of CC meteorite samples typically weakens both absorptions, with the visible band disappearing more rapidly than the 3.0-$\mu$m band \citep{Hiroi.et.al1993,Hiroi.et.al1996}.
The observed OH-band shape and location on T-type asteroids is consistent with CC chondritic composition and extensive acqueous alteration \citep{TakirEmery2012, Rivkin.et.al2022,Kwon.et.al2022}. At the same time, a high ($\sim$50\%) detection rate of the 0.7-$\mu$m band among large T-types indicates similar degree of aqueous alteration to Ch-type asteroids \citep{Kwon.et.al2022}.

Saponite in aqueously-altered CCs may be distinguished by the 0.7-$\mu$m band being located at 0.59-0.67\,$\mu$m vs 0.70-0.75\,$\mu$m for serpentine-group phyllosilicates \citep{Cloutis.et.al2011a,Cloutis.et.al2012}. Figure~\ref{FIG:Spectral_Features}, bottom right panel shows two saponite spectra from the NASA Reflectance Experiment LABoratory (RELAB) database available through the Planetary Data System Geosciences Node\footnote{https://pds-geosciences.wustl.edu/spectrallibrary/default.htm}. Similarity of the (121514) feature to the saponite bands further supports significant aqueous alteration and the presence of phyllosilicates on this martian Trojan. Interestingly, while the narrower feature in Fe-poor saponite matches the width of the asteroid feature, Fe-rich saponite better reproduces the 0.55\,$\mu$m shoulder on the asteroid spectrum.

In searching for meteoritic analogs to T-type asteroids, \citet{Kwon.et.al2022} compared LNIR reflectance spectra of the asteroids with laboratory spectra of CM and CI chondrites. The authors found the overall spectral profile as well as the 3-$\mu$m band shape and location in CI chondrites to better match the asteroid spectra. This meteorite group is characterised by solar-like elemental abundances, pervasive aqueous alteration and a low degree of thermal metamorphism \citep{Cloutis.et.al2011a}. Laboratory spectra of CI chondrite samples also show a shortward shift of 0.7-$\mu$m band centres to 0.60–0.65\,$\mu$m \citep{Cloutis.et.al2012}, consistent with the location of the band on (121514) and on T-type asteroids \citep{Kwon.et.al2022}. CI chondrites are also a good compositional match to samples of NEA (162173) Ryugu returned by the \textit{Hayabusa2} spacecraft \citep{Yokoyama.et.al2023}. Ryugu spectra obtained {\it in situ} by the onboard spectrometers clearly show the 3-$\mu$m band, but the 0.7-$\mu$m band is weak or nonexistent \citep{Kitazato.et.al2019,Sugita.et.al2019,Nakamura.et.al2023}.

Based on these considerations, we consider (121514) as an ``end member'' for Main Belt T-type asteroids in terms of its size and heliocentric distance. At its present stable orbit, the asteroid surface should experience subsolar temperatures of 50$-$70\textdegree C and potentially up to $\sim$100\textdegree C \citep{Borisov.et.al2018}, allowing the presence of phyllosillicates similar to those in Ryugu samples and in CI chondrites \citep{Nakamura.et.al2023,Yokoyama.et.al2023}. A direct search for the 3-$\mu$m absorption on (121514) would help confirm the presence and type of phyllosilicates on this martian Trojan.

The 3-$\mu$m band is also present in the Phobos CRISM spectra \citep{Fraeman.et.al2014} but is weaker in BU spectra while the 0.7-$\mu$m band is present only in RU spectra. This implies an exogenous origin for the absorption, such as solar wind surface implantation of $\mbox{H}^{+}$ \citep{McCord.et.al2011} or the infall of hydrated material originating from Mars. However, a martian origin for the 3-$\mu$m band on Phobos was considered unlikely by \citet{Fraeman.et.al2014} due to low transport efficiency of material and the presence of a strong absorption also on Deimos. Surface implantation of solar wind hydrogen is thought responsible for a 3-$\mu$m band on lunar spectra \citep{McCord.et.al2011} but no similar link to the 0.7-$\mu$m band has been demonstrated to-date. 

\citet{Fraeman.et.al2014} matched the Phobos/Deimos 0.65\,$\mu$m feature to (i) a mixture of different-sized Fe particles representing space-weathering products (Fig.~8c in that paper), and (ii) laboratory spectra of samples of the smectite-group phyllosilicate nontronite, heated to 105\textdegree C in a dry $\mbox{N}_{2}$
atmosphere to simulate desiccating conditions on Phobos. The (121514) feature is, however, narrower and shifted shortwards compared to both the desiccated nontronite (ii) and the Phobos feature. The narrowness of the feature also makes the Fe mixture model (i) less appealing in this case, although choosing a different distribution of Fe particles may potentially improve the match. 

We find instead that the spectrum of unheated nontronite, also shown in Fig.~8c of \citeauthor{Fraeman.et.al2014}, matches the (121514) feature better in terms of the profile width and location. Figure~\ref{FIG:Spectral_Features}, bottom right panel shows two slope-removed RELAB spectra of fine-grained (0-0.2\,$\mu$m) and coarse-grained (0-45\,$\mu$m) nontronite. We observe that the absorption feature in the latter spectrum closely matches the \citeauthor{Fraeman.et.al2014} nontronite absorption. Furthermore, the feature location in fine-grained nontronite spectrum matches the asteroid feature as well as Fe-poor saponite and better than coarse-grained nontronite. A potential problem for the unheated nontronite hypothesis is the implied lower surface temperature for (121514), contradicted by first-order thermophysical modelling \citep{LebofskySpencer1989,Borisov.et.al2018} that suggests similar or higher surface temperatures at (121514) given the satellite visible albedos \cite[0.068-0.084;][]{Thomas.et.al1996,Fornasier.et.al2024}.
\section{Conclusions and Future Work\label{sec:conclusions}}
Analysis of a new, high quality 0.50-0.93\,$\mu$m spectrum of (121414), a $\sim$2-km Gyr-stable resident at the $\mbox{L}_{4}$ Lagrangian point of Mars, leads to the following conclusions:
\begin{itemize}
\item \noindent The new spectrum is Bus T-type (or possibly D-type) and with a similar slope (0.62$\pm$0.01\,$\mu\mbox{m}^{-1}$) to T-type Main Belt asteroids. Classification of the spectrum in the \citet{Mahlke.et.al2022} taxonomy as P- or M- class supports a spectral similarity with the martian moons Phobos and Deimos \citep{Wargnier.et.al2025}.
\item A shallow ($\sim$1$\pm$0.1\%) absorption at 0.60-0.65\,$\mu$m suggestive of aqueous alteration in $\gtrsim$80 km T-type Main Belt asteroids \citep{Kwon.et.al2022} indicates that (121514) formed well beyond its present location at 1.5 au from the Sun. Comparison with candidate compositional end members similar to those proposed by \cite{Fraeman.et.al2014} for the martian moons shows good agreement with smectite-group phyllosilicate minerals such as saponite or possibly nontronite. A Fe particle mixture model proposed for the Phobos/Deimos feature seems a poorer match to the narrow asteroid feature.
\end{itemize}

Future colour photometry and/or spectrophotometry of (121514) exploiting the full spectral bandwidth of classification algorithms \citep{DeMeo.et.al2009, Mahlke.et.al2022} would allow a more comprehensive search for spectral analogues, including meteorites and returned samples. The expected {\it in situ} investigation of Phobos and Deimos and return of Phobos samples to Earth in the 2030s by the MMX mission should provide new clues into the relationship between the martian moons and other solar system objects \citep{Wargnier.et.al2025}. Insight on surface evolution processes on Phobos and Deimos during the close-range observation and landing phases of the mission would also help determine how the surfaces of Trojans such as (121514) might have evolved in comparison.

In situ investigation of (121514) by a rendezvous and/or sample return would be highly desirable \citep{Wargnier.et.al2025}. \citet{Wickhusen.et.al2023} studied mission modes to the Martian Trojans preceded by a Mars flyby and found that, while $\mbox{L}_{5}$ Mars-trailing Trojans are readily accessible with such modes, $\mbox{L}_{4}$ Trojans such as (121514) are more challenging to reach due to their orbital location well ahead of Mars. A alternative mission mode would be a high-speed (5$-$10 km $\mbox{s}^{-1}$) flyby of (121514) near one of the ecliptic nodes of the orbit by a spacecraft launched on a standard Earth-Mars low-energy transfer \citep{BateMullerWhite1972} without approaching Mars itself. Such a mission should yield spatially-resolved optical measurements of $\sim$50\% of the surface of similar quality to those obtained from spacecraft flybys of near-Earth asteroids \cite[eg 4179 Toutatis;][]{Huang.et.al2013}.

\printcredits
\section*{Declaration of competing interests}
The authors have no known competing financial interests or personal relationships that could have appeared to influence the work reported in this paper.

\section*{Data availability}
Data will be made available upon reasonable request.

\section*{Acknowledgements}
The results obtained in this paper are based on observations made with the Gran Telescopio Canarias (GTC), installed in the Spanish Observatorio del Roque de los Muchachos of the Instituto de Astrof\'{i}sica de Canarias, in the island of La Palma. This publication makes use of data products from the Wide-field Infrared Survey Explorer, which is a joint project of the University of California, Los Angeles, and the Jet Propulsion Laboratory/California Institute of Technology, and NEOWISE, which is a project of the Jet Propulsion Laboratory/California Institute of Technology. This research utilizes spectra acquired by {\it investigator name(s)} with the NASA RELAB facility at Brown University. IRAF is distributed by the National Optical Astronomy Observatory, which is operated by the Association of Universities for Research in Astronomy (AURA) under a cooperative agreement with the National Science Foundation. We wish to thank Andrew Rivkin and Richard Binzel for making available to us their SMASSII spectra of Phobos and Deimos, and Abigail Fraeman for re-reducing her MRO CRISM spectra of Phobos and Deimos. The paper also benefitted from discussions with Tom Seccull on potential causes for the 0.7\,$\mu$m absorption on (121514) and the martian moons. This work was partially supported via grant ST/R000573/1 from the UK Science and Technology Facilities Council. G.B.~acknowledges partial support by grants: K$\Pi$-06-H88/5 ``Physical properties and chemical composition of asteroids and comets - a key to increasing our knowledge of the Solar System origin and evolution'' by the Bulgarian National Science Fund. Astronomical Research at the Armagh Observatory and Planetarium is grant-aided by the Northern Ireland Department for Communities (DfC).

\bibliographystyle{cas-model2-names}
\bibliography{121514_GTC}
\end{document}